\documentclass[11pt,a4paper]{article}
\usepackage[margin=22mm,includefoot]{geometry}
\usepackage[T1]{fontenc}
\usepackage[utf8]{inputenc}
\usepackage{lmodern,microtype}
\usepackage{amsmath,amssymb,booktabs,tabularx,array,graphicx,multirow}
\usepackage[numbers,sort]{natbib}
\usepackage{caption,float}
\usepackage{enumitem}
\usepackage[colorlinks=true,linkcolor=black,citecolor=black,urlcolor=blue]{hyperref}
\setlist[itemize]{itemsep=1pt,topsep=3pt,leftmargin=1.5em}
\setlist[enumerate]{itemsep=1pt,topsep=3pt,leftmargin=1.8em}

\newcolumntype{Y}{>{\raggedright\arraybackslash}X}
\newcolumntype{C}{>{\centering\arraybackslash}X}
\newcommand{\IS}{Instruct \& Scope}
\newcommand{\SA}{Shape \& Align}
\newcommand{\EE}{Execute \& Evolve}
\newcommand{\LA}{Learn \& Adapt}
\newcommand{\zenodo}{\url{https://doi.org/10.5281/zenodo.25800750}}
\hypersetup{pdftitle={Framed or Unframed? What D-POAF Adds to AI Coding Agents: Context, Traceability and Governed Adaptation},pdfauthor={Azzeddine Ihsine and Sara Ihsine}}
\title{\textbf{Framed or Unframed?}\\[4pt]
What D-POAF Adds to AI Coding Agents:\\Context, Traceability and Governed Adaptation}
\author{Azzeddine Ihsine \qquad Sara Ihsine\\[3pt]
\small Inovionix\\[2pt]
\small \texttt{azzeddine.ihsine@inovionix.com, sara.ihsine@inovionix.com}}
\date{}
\begin{document}
\maketitle
\begin{abstract}
AI coding agents can deliver functional code from brief prompts, but organisations also need traceable decisions, verification records, and governed adaptation. We evaluate four D-POAF phases on two author-designed Python projects with frozen hidden tests, drawing on 102 completed runs: 78 original Codex CLI and Claude Code runs, 12 Codex information-matched and sequencing controls, and 12 matched Codex cross-Wave governance continuations. Full framing passed 100\% of final hidden tests, compared with 85.6\% to 95.9\% for brief-only prompts (a 10.3-point mean difference), yet an information-rich direct prompt also reached 100\% in all six follow-up runs. Thus the original accuracy gap cannot be attributed specifically to the four-phase process. Framed conditions additionally recorded links between Feature Blocks, Prompt Actions, commits, and delivery checks. In a targeted Learn \& Adapt experiment, a bundled versioned security rule, simulated approval, and executable check passed 9/9 later-field checks versus 5/9 for review and code repair alone. The difference occurred in the Leave project (6/6 versus 2/6), not Expense (3/3 in both). A historical review-and-fix condition reached 5/6 in Leave, highlighting temporal and run-to-run variability. Repeated fields are correlated and injected lint defects prevent a clean comparison of governance costs. Corrected Codex token accounting shows that information-rich direct prompting used 21\% to 23\% of full framing's tokens on these tasks, without its structured governance artefacts. Native ODP optimisation and whole-Wave behavioural reproducibility are outside the study. Results distinguish information sufficiency, instrumented traceability, and exploratory rule propagation without claiming general industrial effectiveness.
\end{abstract}

\section{Introduction}
Coding agents such as Codex CLI and Claude Code no longer complete lines. They read a repository, edit many files, run tests and iterate until a task is done, and they now author a large and fast-growing share of public pull requests \citep{li2025aidev,aidev2026}. The question for an organisation is no longer whether an agent can write the code, but what it must be told, and in what form, for the code to meet the organisation's requirements, standards and security rules, and for the work to remain auditable afterwards. Practitioners answer with context files such as \texttt{AGENTS.md} \citep{chatlatanagulchai2025,galster2026}, with spec-driven development tools that make a written specification the source of the implementation \citep{agarwal2026,piskala2026}, and with workflows that gate each step behind a review \citep{abdo2026}. The evidence that these practices help is thin and mixed. Context files did not improve the success of agents on repository issues and raised their cost by more than 20\% \citep{gloaguen2026}, specification artefacts in open-source pull requests did not reduce defects once task complexity was controlled \citep{hill2026}, and experienced developers were slower, not faster, with early-2025 AI tools in a randomised trial \citep{becker2025}.

D-POAF is a delivery framework designed for teams that develop with AI \citep{dpoafspec}. It organises the work in four phases. In \IS, the organisation states what must be built and how: requirements with acceptance criteria, the technical architecture, coding and testing standards, security rules and reusable skills. In \SA, the work is cut into Feature Blocks grouped by module and placed in a decision matrix of value, effort and risk, then ordered by an Optimal Development Path (ODP) \citep{articleB}, and each block becomes one Prompt Action. In \EE, each Prompt Action is checked, fixed if needed and recorded with a proof of delivery. In \LA, evidence from delivery, value and reliability is meant to drive approved, versioned changes to future instructions, controls and governance, not just written lessons. A Wave is a verifiable governance and work unit, not a timeboxed sprint. Each phase costs effort before or around the agent's work. If a phase brings nothing, it should be dropped, and if it brings something other than code quality, that something should be named.

This paper measures the contributions and limits of each phase on two projects written for the study and scored by hidden tests unavailable to the agents. We compare a direct prompt containing a brief, stack and interface (A) with a richer framed condition (B), its phase ablations, and a subsequent direct prompt with comparable essential requirements (A-INFO). The original A versus B comparison changes the available specification and process together, while A-INFO tests whether full framing still raises final hidden-test scores once information is supplied. We also measure architecture, process traceability, staged delivery and the recovery from a forgotten rule. We distinguish an initial, limited lesson-writing mechanism from a subsequent controlled test of governed rule propagation. A complete Wave-reproduction experiment is reserved for a separate study. We ask six research questions.
\begin{enumerate}[label=\textbf{RQ\arabic*}]
\item Does the full framing improve the code an agent produces over a direct prompt, and on which kinds of requirements?
\item What does each phase contribute to final quality, judged by removing it?
\item What do \SA{} and \EE{} bring beyond final quality, in traceability, evidence recording and staged delivery?
\item Does the limited review-and-lessons instantiation of \LA{} carry a forgotten rule forward once it has been found?
\item What does each phase cost?
\item Does a versioned, executable governance update carry an omitted security rule into later Waves better than a review and code repair alone?
\end{enumerate}

The contributions are fourfold. First, we report 102 analysed agent runs, including the 78-run phase-ablation study, 12 information-matched and dependency-valid controls, and 12 matched post-Wave governance continuations. Second, we show that a rich direct prompt can reach the same final-test ceiling as the fully framed process on the two projects, while the latter leaves stronger structural decision and verification records. Third, we provide a controlled, independent SEC-10 check of an approved, versioned governance amendment on newly introduced fields in later Waves, including a negative result on one project and an explicit harness failure mode. Fourth, we distinguish observed code quality, mechanically generated traceability, rule propagation and costs. Native ODP optimisation is evaluated elsewhere \citep{articleB}, and behavioural reproduction of complete Waves is reserved for future work. The original prompts, benchmarks and outputs remain in a restricted package for authorised verification. The public supplement contains aggregates and methodological amendments.

The paper is organised as follows. Section~\ref{sec:related} reviews related work. Section~\ref{sec:framework} describes how each phase was implemented. Section~\ref{sec:design} presents the projects, conditions, agents and measures. Section~\ref{sec:results} reports the results by research question. Section~\ref{sec:discussion} discusses them, Section~\ref{sec:threats} lists the threats to validity and Section~\ref{sec:conclusion} concludes.

\section{Related Work}
\label{sec:related}
\subsection{AI assistance, productivity and code quality}
Early controlled studies measured speed. Developers with GitHub Copilot implemented an HTTP server 55.8\% faster than a control group \citep{peng2023}, but the task was small, self-contained and chosen to suit the tool. In a randomised trial on their own mature repositories, 16 experienced open-source developers took 19\% longer with early-2025 AI tools, while believing they had been faster \citep{becker2025}. The difference between the two settings is the one this paper studies: real tasks carry implicit requirements, conventions and constraints that a short prompt does not state. Security studies point in the same direction. About 40\% of 1{,}689 programs completed by Copilot in security-relevant scenarios were vulnerable \citep{pearce2022}, participants with an AI assistant wrote less secure code while believing it more secure \citep{perry2023}, and 29.5\% of Python snippets generated by Copilot and found in public GitHub projects contained security weaknesses \citep{fu2025}. These studies show that the default output of an assistant omits what nobody asked for. They do not test whether stating the missing rules, standards and criteria in a structured way closes the gap, which is what \IS{} attempts.

\subsection{Agentic software engineering and its evaluation}
Benchmarks such as SWE-bench evaluate agents on real issues with the tests written by the project's developers \citep{jimenez2024}, and agent designs such as SWE-agent improve results by giving the model better tools to navigate and edit a repository \citep{yang2024}. Multi-agent systems such as ChatDev and MetaGPT reproduce a software process with roles and phases, from design to testing, inside the agent system \citep{qian2024,hong2024}. Mining studies now follow agents in the wild through their pull requests \citep{li2025aidev,aidev2026}. These works ask how capable an agent is, or how an agent should be built. Our question is different: given a capable commercial agent used as is, what should the organisation provide around it? Issue-resolution benchmarks are also a poor fit for that question, since an issue in a mature repository already lives inside an architecture, a test suite and conventions, whereas the framing studied here must supply them for new work. We therefore wrote projects in which the requirements, the company rules and the hidden tests are known, and kept the tests out of the agent's reach.

\subsection{Context engineering and context files}
Agent tools read repository-level instructions from files such as \texttt{AGENTS.md} or \texttt{CLAUDE.md}. Studies of thousands of repositories describe what these files contain, mostly build commands, conventions, architecture and testing guidance, and how they evolve \citep{chatlatanagulchai2025,galster2026}. The only controlled evaluation we know of found no improvement in task success on SWE-bench tasks and on issues from repositories with developer-written files, and an increase in cost of more than 20\% \citep{gloaguen2026}. Agents followed the instructions, but unnecessary requirements made the tasks harder. Our setting differs on the point that matters: in an issue-fixing task, most of the context is already in the code, whereas in new work the requirements, criteria and rules exist nowhere else. The comparison between the two results helps locate where context pays.

\subsection{Specification-driven and gated workflows}
Spec-driven development makes a written specification the artefact from which implementation proceeds, and tools such as GitHub Spec Kit and Amazon Kiro now organise agent work in stages from specification to plan, tasks and implementation \citep{piskala2026,agarwal2026}. Interviews show that practitioners use it selectively, that specifications drift from the code and that teams cannot separate its benefits from model improvements \citep{agarwal2026}. A matched study of 88{,}052 pull requests found no lower defect rate for pull requests with specification artefacts once task complexity was controlled \citep{hill2026}. An audit-trail study of a gated spec-driven workflow with Claude Code found that controls enforced by instructions and executed by the model itself were followed only in part, and suggested, without testing it, that controls run by tooling would do better \citep{abdo2026}. D-POAF belongs to this family. Its distinct emphasis here is the documented path from governed requirements through scoped actions to recorded verification and the intended propagation of approved changes between Waves. A limited staged-disclosure test examines whether external tooling can constrain the scope of each agent step more reliably than an instruction alone.

\subsection{Feedback loops, governance adaptation and self-correction}
Language models can revise output after self-feedback \citep{madaan2023}, written reflection \citep{shinn2023} or executable tests. \EE{} applies the executable form through checks. In the D-POAF reference model, however, \LA{} is an evidence-to-action governance loop: outcomes and shortfalls in Proof of Delivery (PoD), Proof of Value (PoV) and Proof of Reliability (PoR) can change later scope, tests, decision limits or policies under explicit authority \citep{dpoafframework}. A retrospective note alone does not establish that a rule was accepted, versioned and enforced in the next Wave. This study tests the narrower effect of written lessons after a review and code correction, rather than the whole adaptation mechanism.

\subsection{Traceability and prioritisation}
Requirements traceability, the ability to follow a requirement forward to its implementation and backward to its origin, has long been recognised as difficult to maintain by hand \citep{gotel1994}. With agents, every change is produced by a prompt, so the chain from requirement to code can in principle be recorded by construction. Prioritisation research has proposed many ways to order requirements, from the cost-value approach of \citet{karlsson1997} to the economic sequencing of flow-based development \citep{reinertsen2009}, and reviews note that empirical validation is scarce \citep{achimugu2014}. Our earlier work evaluated the ODP, which orders Feature Blocks by tier, dependencies and value against effort and risk, on replays of recorded project histories \citep{articleB}, and studied dependencies discovered during work \citep{articleC} and their visibility across modules \citep{articleM}. The present study treats the prioritisation algorithm as a component of the setting, not as its primary subject. The algorithmic evaluation of native ODP is reported separately \citep{articleB}.

\section{The Four Phases as Implemented}
\label{sec:framework}
Table~\ref{tab:phases} summarises what each phase gives the agent in this study. A harness written for the study plays the role of the organisation. It prepares the workspace, writes the framing files, sends one prompt per agent call, runs the checks and commits the result to git after every call. Every agent call starts a new session without conversation memory, so continuity between steps passes only through the repository. This makes the files of each phase the only channel through which it can act.

\begin{table}[!tbp]
\centering\small
\caption{What each D-POAF phase provides to the agent in the study, and the condition that removes it.}
\label{tab:phases}
\begin{tabularx}{\linewidth}{p{2.6cm}Yp{1.5cm}}
\toprule
Phase & Files and steps provided by the harness & Removed in \\
\midrule
\IS & \texttt{docs/scope/requirements.md} (requirements with acceptance criteria), \texttt{docs/kb/} (architecture, domain, security, coding standards, testing policy, API conventions, decisions), \texttt{docs/skills/} (company skills such as adding an endpoint or writing tests), \texttt{AGENTS.md} copied to \texttt{CLAUDE.md}, and the most relevant knowledge-base passages found by BM25 search \citep{robertson2009} added to each prompt & B-IS \\
\SA & \texttt{docs/plan/waveN.md} with modules, Feature Blocks and their matrix scores (value, effort, risk on 1 to 5), ordered by the simplified ODP. One Prompt Action per Feature Block, each committed and tagged with its block & B-SA \\
\EE & After each Prompt Action, \texttt{tools/check.py} runs the agent's tests, ruff, layer rules, bandit, a requirement-to-test trace and a start-up test. Up to two fix rounds. A JSON proof of delivery per Prompt Action in \texttt{.dpoaf/evidence/} & B-EE \\
\LA & Narrow surrogate: the harness writes a report of checks and findings, then the agent writes \texttt{docs/kb/lessons.md} for the next wave. No versioned policy promotion, decision authority or PoV/PoR follow-up is tested & B-LA \\
\bottomrule
\end{tabularx}
\end{table}

\paragraph{\IS.} The direct condition A receives the functional brief of the wave, the technology stack and the names of the interface entry points, which is what a developer would put in a careful prompt. Everything else in \IS{} exists only in the framing: the acceptance criteria that refine each requirement, the layered architecture with forbidden imports between layers, the rules for storing passwords, checking ownership and escaping exported data, the testing policy and the skills. The agent is told to follow \texttt{AGENTS.md}, which lists the sources of truth, the standards, the skills and the limits of what it may decide alone.

\paragraph{\SA.} Each project is cut into modules and Feature Blocks. Each block lists its requirements, a goal, its prerequisites and three scores. The study uses a simplified ODP: among the blocks whose prerequisites are done, the next is the one with the highest ratio of value to effort plus risk, with ties broken by identifier. The full ODP of D-POAF, with its tiers and its business-value and effort-risk scales \citep{articleB}, was not used. Each Prompt Action names one block, gives its goal and requirements and asks the agent to implement only this block.

\paragraph{\EE.} The checks are visible to the agent, which can run them itself and is asked to do so. They are not the hidden tests. When a check fails after a Prompt Action, the agent receives the report and has two rounds to fix it. Each Prompt Action leaves a proof that lists the checks run, their results and the requirements covered. In a real team a human reviewer would read these proofs. In the study the harness plays that role, so the effect of a human review is not measured.

\paragraph{\LA.} This phase is an operational adaptation loop, not merely a retrospective meeting. A shortfall in proof of delivery (PoD), observed value (PoV), security, performance or reliability (PoR) should create evidence, a decision under an authorised role, and a controlled change to the effective context of later Waves. Such changes may revise living governance rules, organisational Dynamic Laws, acceptance criteria, Prompt Actions, policy gates or execution permissions. The original experiment implemented only an end-of-wave review and a short written lessons file. A later SEC-10 study tested a narrower but executable transition: a simulated approval yielded an explicit versioned rule and a check loaded by later Waves. Neither implementation measures PoV improvement, production governance workflows, human approval or the independent contributions of rules versus gates.

\paragraph{Wave context and proof boundary.} \IS{} can encompass business intent, functional contracts, architecture, decision rights, governance versions, permitted tools, retrieval sources, model configuration and proof thresholds, not merely a longer prompt. \SA{} translates the available context into Feature Blocks and Prompt Actions. A Wave is a verifiable governance and work unit, not a Scrum timebox. The study records prompts, some model/runtime metadata, commits, checks and context versions. It does not verify every possible organisational context dimension or demonstrate exact, end-to-end behavioural replay. That broader reproduction question is treated as separate future work.

\section{Study Design}
\label{sec:design}
\subsection{Projects and hidden tests}
Two projects were written specifically for this study and were not publicly released to the agents (Table~\ref{tab:projects}). Their novelty reduces obvious benchmark memorisation, but does not establish what the commercial models may have encountered during training. Each comes in waves, and the last wave changes rules that earlier waves implemented, to test whether framing protects existing behaviour. Each has a reference solution that passes all its hidden tests. The hidden tests were frozen before the first run and their SHA-256 fingerprints were recorded in the protocol. They never reside on the machine where the agents run. After each run, the measurement copies the repository state of each wave into a separate environment and runs the hidden tests there.

\begin{table}[!tbp]
\centering\small
\caption{Reference projects. Hidden tests are counted at the last wave, by category.}
\label{tab:projects}
\begin{tabularx}{\linewidth}{lYccc}
\toprule
Project & Domain and form & Waves & Requirements & Hidden tests (brief, criteria, security) \\
\midrule
Leave & HR leave management, web API (FastAPI, SQLite), rule change in wave 3 & 3 & 14 & 65 (22, 30, 13) \\
Expense & Expense claims, Python library (SQLite), rule change in wave 2 & 2 & 8 & 44 (11, 26, 7) \\
\bottomrule
\end{tabularx}
\end{table}

The hidden tests fall in three categories, reported separately so that ``the agent codes better'' is not confused with ``the agent was told the expected answer''. \emph{Brief} tests check behaviour that follows from the brief alone, which every condition receives. \emph{Criteria} tests check cases that only the acceptance criteria specify, such as refusing a leave request that starts in the past or excluding rejected claims from monthly totals. \emph{Security} tests check access control, password storage, injection and the escaping of exported data. Brief tests provide the closest information-matched comparison, but even they may be influenced by different workflow budgets and coding conventions. Criteria tests largely measure whether requirements omitted from A are conveyed through the framing. They cannot by themselves identify a benefit from the four-phase structure over an information-matched prompt. A sensitivity check introduced three defects into a copy of the reference solution (plain-text passwords, a removed ownership check and a removed overlap rule): six hidden tests failed, all in the expected categories.

\subsection{Conditions}
Table~\ref{tab:conditions} lists the conditions. The original 78-run campaign included A, B, four phase ablations, and ordering and forgotten-rule variants documented in protocol amendments. A subsequent 24 December 2026 amendment added A-INFO and B-G-TOPO, each run three times on each project with Codex on 26 December (12 further runs). Their results were measured after execution with the same frozen hidden-test oracle. These added controls were chosen after examining the original results, so their contrasts are exploratory and not independent prospective confirmations. A separate 27 and 28 December follow-up contributed 12 paired post-Wave continuations (RF versus GOV) using six frozen Wave~1 seeds. The follow-up shares the two project domains but has a different SEC-10-focused endpoint. It should not be pooled with the 90 earlier final-code-quality runs.

\begin{table}[!tbp]
\centering\small
\caption{Conditions. IS, SA, EE and LA mark the phase ablations. RF and GOV are separate, matched post-Wave continuations, not a further factorial ablation.}
\label{tab:conditions}
\begin{tabularx}{\linewidth}{lccccYc}
\toprule
Code & IS & SA & EE & LA & Purpose & Runs \\
\midrule
A & & & & & Direct prompt: brief, stack, interface, one call per wave & 12 \\
B & \checkmark & \checkmark & \checkmark & \checkmark & Full framing & 12 \\
B-IS & & \checkmark & \checkmark & \checkmark & Contribution of \IS & 6 \\
B-SA & \checkmark & & \checkmark & \checkmark & Contribution of \SA: one prompt per wave & 6 \\
B-EE & \checkmark & \checkmark & & \checkmark & Contribution of \EE: no checks, fixes or proofs & 6 \\
B-LA & \checkmark & \checkmark & \checkmark & & Contribution of \LA: no review or lessons & 6 \\
\midrule
B-ODP & \checkmark & \checkmark & \checkmark & \checkmark & Feature Blocks in random order & 6 \\
B-G & \checkmark & \checkmark & \checkmark & \checkmark & Requirements disclosed block by block, ODP order & 6 \\
B-G-RND & \checkmark & \checkmark & \checkmark & \checkmark & Requirements disclosed block by block, random order & 6 \\
B-OM & \checkmark & \checkmark & \checkmark & \checkmark & Rule SEC-10 omitted, found by review after wave 1, with lessons & 6 \\
B-OM-LA & \checkmark & \checkmark & \checkmark & & Rule SEC-10 omitted, found by review after wave 1, no lessons & 6 \\
\midrule
A-INFO & & & & & Direct prompt with comparable requirements, criteria and company rules & 6 \\
B-G-TOPO & \checkmark & \checkmark & \checkmark & \checkmark & Staged disclosure, dependency-valid random block order & 6 \\
\midrule
RF & \multicolumn{4}{c}{continuation} & Wave 1 review + fix, no revised governance rule & 6 \\
GOV & \multicolumn{4}{c}{continuation} & Same seed and fix, approved versioned rule + visible test gate & 6 \\
\bottomrule
\end{tabularx}
\end{table}

\paragraph{Secondary sequencing control.} The original staged-disclosure extension compared a simplified ODP ordering with unconstrained random sequences. A later audit found that 11 of 15 random wave sequences placed at least one Feature Block ahead of its prerequisites. We therefore do not use that contrast to establish a ranking effect. The supplementary B-G-TOPO condition instead samples an eligible block at each step from those whose prerequisites have been satisfied, keeping the same staged disclosure as B-G. Its ordering outcomes are reported briefly as a methodological control. The native ODP's broader merits belong to the separate study \citep{articleB}. All original outcome files are retained in the public aggregate archive so the unfavourable or confounded comparisons remain inspectable.

\paragraph{Forgotten rule.} The original forgotten-rule experiment tests \LA. Rule SEC-10, which limits every free-text field to 500 characters, is left out of the framing in all conditions. At the end of wave 1, an automatic security review finds that the rule is not applied to a wave-1 field, gives the rule to the agent and asks for a fix. In B-OM the finding also enters the end-of-wave report and the agent writes its lessons. In B-OM-LA the review and the fix are the same, without report or lessons. Hidden tests then check the rule on fields introduced in later waves, which the review never named: the rejection comment (wave 2) and the holiday name (wave 3) in the leave project, and the rejection reason (wave 2) in the expense project. The field named by the review serves as a check that the fix was made. Hypothesis H7 states that B-OM applies the rule to new fields more often than B-OM-LA. The same tests were run on the existing B and B-LA runs, which had no review, as a baseline.

\subsection{Matched cross-Wave governance extension}
\label{sec:govdesign}
The later extension tests a distinct mechanism of \LA{}. For each project and repetition, RF (review plus fix) and GOV (governed adaptation) start from the \emph{same frozen Wave~1 repository snapshot}. Both inherit the discovered SEC-10 violation and the corresponding code correction. The rule limits free-text input to 500 characters. RF receives the corrected code but does not introduce a new formal governance version. GOV additionally receives a simulated approval decision labelled G2, a versioned policy statement and a visible executable test for SEC-10, available in the agent context for later Waves. The GOV intervention therefore bundles a policy document, an approval record, instructions and an executable gate: this experiment does not isolate those components. The approval is performed by the experimental harness and is not an observed human governance decision or a test of a deployed D-POAF service.

Each project contributes three paired RF/GOV replications (12 agent continuations). The independent outcome is a narrow hidden-test assessment conducted \emph{after} generation: a new 501-character value must be rejected on fields introduced in Wave~2 or Wave~3 (two such fields per Leave run and one per Expense run). A separate set checks the original Wave~1 field. These tests are withheld from the agents, and the two policies receive the same later-Wave tasks. Counts of tests are descriptive repeated field checks, \emph{not} independent experimental subjects. The unit of repetition is the seed-paired run. The follow-up was constructed after seeing results from the earlier study and has only three matched seeds per project.

\paragraph{Instrument audit.} In the executed GOV protocol, the injected visible test files had formatting violations under Ruff (E401/E501). As a consequence, all 27 logged whole-gate attempts have \texttt{pass\_all\_checks=false}, prompting extra repair calls. When run in isolation, the nine visible SEC-10 behavioural tests pass, but we do \emph{not} count the full in-loop gate as passing. This defect may have changed agent behaviour and invalidates a clean GOV-versus-RF token or elapsed-time comparison. The original archives are preserved. Their records have not been retroactively modified. The narrower post-hoc hidden SEC-10 results are reported with this caveat.

\subsection{Agents and runs}
Two commercial agents were run with study-specific configuration folders, so that personal settings could not influence them. Codex CLI 0.179.0 ran \texttt{codex exec} with the model gpt-6.3-astra, reasoning effort ``medium'', no approval requests, a workspace-write sandbox and no network. Claude Code 2.1.353 ran \texttt{claude -p} with claude-sonnet-5-5, edits accepted automatically and shell tools limited to the commands the checks need. Each condition was run three times per project. Codex completed 66 original runs, 12 information/scheduling controls and 12 RF/GOV continuations (90 Codex runs), while Claude Code completed 12 original A/B runs because its subscription quota did not allow more. A local open model was planned but dropped, as it was too slow on the available hardware. The order of runs was drawn at random with a fixed seed. A run interrupted by a usage limit was discarded and restarted from scratch, and the harness kept the machine awake. All 102 runs included in this report completed. Six additional REPLAY continuations were archived in the private research record but are excluded from the present analysis and public release because full Wave reproducibility is reserved for a separate study. Supplementary Codex executions declared the same model identifier as the originals, but elapsed time, backend revisions and environment cannot be assumed identical across dates. Hidden tests for the 12 information/scheduling workspaces were rerun in a separate Python environment after transfer, with frozen oracle fingerprints verified. The RF/GOV extension was also assessed independently with its separate frozen SEC-10 tests.

\subsection{Measures}
The primary outcome is the share of hidden tests passed at the last wave. Secondary outcomes are the share per category, regressions (hidden tests passed at wave $k-1$ and failed at wave $k$), architecture (number of source files, share of code in the largest file, typed functions, files that mix SQL with business rules, compliance with the layer rules), the agent's own tests, statement coverage of the code by the hidden tests, bandit findings of medium or high severity, traceability and cost. Traceability is measured on the git history: the share of commits tied to a Prompt Action and its Feature Block, the share of requirements with a recorded proof of delivery, the share of lines of the final code that \texttt{git blame} attributes to a commit tied to a Prompt Action, and the share of agent calls whose exact prompt is logged. Cost for the historical and information/scheduling comparisons is the number of tokens, including cached input once, the number of agent calls and the elapsed time. The RF/GOV costs are excluded from comparative claims because the faulty visible lint gate induced additional repair loops. For Codex, reported cached input is a subset of input tokens, so the correct total is \(\text{input tokens}+\text{output tokens}\), not input plus cached plus output. Historical Codex results and the associated cost figure were recalculated from per-run logs. Claude Code telemetry uses different fields and its estimated prices were not modified by this correction.

The \emph{value curve} measures the order of delivery. After each Prompt Action, the hidden tests of the current wave are run on the committed state. Each test is weighted by the value score (1 to 5) of the Feature Block that owns its requirement, and the value of a step is the weighted share of tests passed. We summarise a run by the area under this curve, the mean value over the Prompt Actions of each wave averaged over waves, by the value after Prompt Action $\lceil n/2\rceil$ of a wave of $n$ blocks, and by the value after the first Prompt Action.

\subsection{Statistical analysis}
The experimental unit for within-project comparisons is the run. Inferences about projects beyond these two cases are not supported. Contrasts are computed within strata (agent by project) and averaged over strata. Significance is assessed by exact stratified permutation tests that permute condition labels within each stratum, with the mean of per-stratum differences as statistic. With three runs per condition, a single stratum cannot reach $p<0.10$, so inference rests on pooled strata: four for B against A, two for Codex-only contrasts. Holm's correction \citep{holm1979} is applied to the five primary contrasts (B against A and against each phase ablation). Within strata we report bootstrap confidence intervals and Cliff's delta \citep{cliff1993}, following common guidance for randomised algorithms in software engineering \citep{arcuri2011}. Secondary measures are primarily descriptive. The 12 information/scheduling runs were planned after the main analyses, and A-INFO is compared with historical rather than concurrent B. We report that contrast descriptively, not as a clean randomised comparison. For the simplified ordering check, a two-sided exact permutation test over three runs per condition in each of two project strata gives a nominal $p$-value. This comparison is exploratory and has limited power. The RF/GOV comparison is reported by project and matched replication without a confirmatory significance claim: there are too few independent projects and seed pairs to support broad inference.

\section{Results}
\label{sec:results}
\subsection{RQ1: the full framing against a direct prompt}
\begin{figure}[!tbp]
\centering
\includegraphics[width=\linewidth]{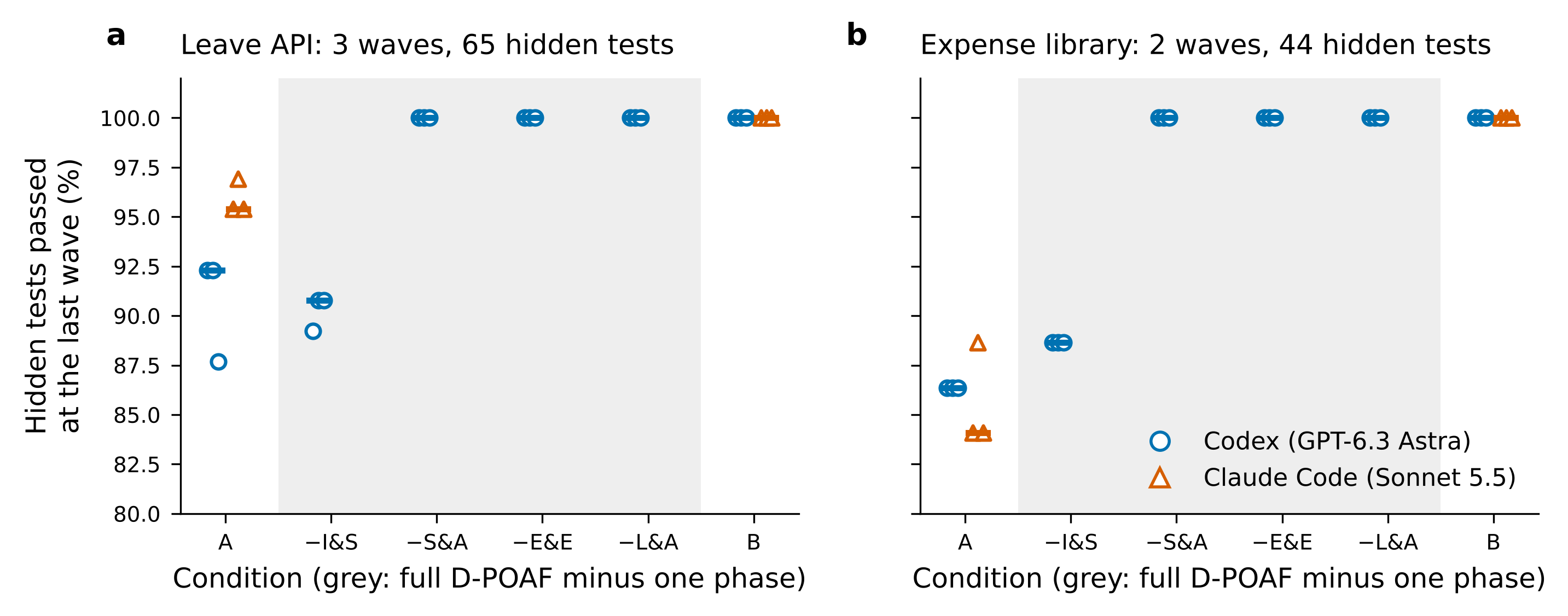}
\caption{Hidden tests passed at the last wave, per run. Circles: Codex. Triangles: Claude Code (A and B only). Short bars mark medians. Grey: full framing minus one phase. Removing \IS{} brings Codex back to the level of the direct prompt, removing any other phase leaves it at 100\%.}
\label{fig:hidden}
\end{figure}

Figure~\ref{fig:hidden} and Table~\ref{tab:main} show the main result. Every one of the 30 runs of B, B-SA, B-EE and B-LA passed all hidden tests at the last wave, for both agents and both projects. Direct prompting passed 90.8\% (Codex) and 95.9\% (Claude Code) on the leave project and 86.4\% and 85.6\% on the expense project. Pooled over the four strata, B passes 10.3 points more hidden tests than A ($p=10^{-5}$, Holm $5\times10^{-5}$), and Cliff's delta is 1 in every stratum: every B run beats every A run.

\paragraph{Information-matched follow-up.} Six new A-INFO runs, three per project with Codex, received the brief plus acceptance criteria, prescribed architecture and security rules without the Feature Block, Prompt Action or delivery-proof workflow. All six passed every hidden test at their final wave: 65/65 on Leave and 44/44 on Expense per run. They also complied with the specified layer rules. This equals the original B and the supplementary B-G-TOPO ceiling of 100\% (Table~\ref{tab:matched}). The result identifies a crucial limitation of the original 10.3-point gap: the richer context is sufficient for final-test conformity here, and a further code-quality advantage of the four-phase workflow is not evidenced. This is not byte-for-byte identical prompting, nor is A-INFO a simultaneous control for historical B. It does not assess governance outputs or more demanding projects.

\begin{table}[!tbp]
\centering\small
\caption{Codex final hidden-test success, three runs per project and condition. A and B are historical. A-INFO and B-G-TOPO are supplementary. Percentages are means of repeated runs, not independent test populations.}
\label{tab:matched}
\begin{tabularx}{\linewidth}{lYYYY}
\toprule
Project & A (brief) & A-INFO (rich prompt) & B (four phases) & B-G-TOPO (gated) \\
\midrule
Leave (65 tests) & 90.8\% & 100\% & 100\% & 100\% \\
Expense (44 tests) & 86.4\% & 100\% & 100\% & 100\% \\
\bottomrule
\end{tabularx}
\end{table}

\begin{table}[!tbp]
\centering\small
\caption{Hidden tests passed at the last wave (\%), mean of three runs. Pooled contrasts average per-stratum differences, with exact stratified permutation tests. Holm's correction covers the five primary contrasts.}
\label{tab:main}
\begin{tabularx}{\linewidth}{llYYYYYY}
\toprule
Agent & Project & A & B-IS & B-SA & B-EE & B-LA & B \\
\midrule
Codex & Leave & 90.8 & 90.3 & 100 & 100 & 100 & 100 \\
Codex & Expense & 86.4 & 88.6 & 100 & 100 & 100 & 100 \\
Claude Code & Leave & 95.9 & & & & & 100 \\
Claude Code & Expense & 85.6 & & & & & 100 \\
\midrule
\multicolumn{8}{l}{B $-$ A, 4 strata: +10.3 points, $p=10^{-5}$, Holm $5\times10^{-5}$} \\
\multicolumn{8}{l}{B $-$ B-IS, Codex, 2 strata: +10.6 points, $p=0.005$, Holm 0.02} \\
\multicolumn{8}{l}{B $-$ B-SA, B $-$ B-EE, B $-$ B-LA, Codex: 0 points, $p=1$} \\
\bottomrule
\end{tabularx}
\end{table}

The gain lies where the conditions differ most in supplied information (Table~\ref{tab:cat}). On brief tests, which every condition can satisfy from the brief alone, B passes 1.5 points more than A, a difference that is not significant ($p=0.40$). On criteria tests the gain is 16.5 points ($p=10^{-5}$), and on security tests 7.1 points ($p=0.005$). The failures of A are telling. Both agents missed the two-step audit trail and the rule that HR cannot decide before the manager in the leave project, and refused neither empty descriptions nor future dates in the expense project. Codex also accepted leave requests that start in the past or contain only weekend days. Both agents, in every A run of the expense project, exported claims to CSV without neutralising cells that start with a formula character, a known injection vector that the security rules of the framing name explicitly. For the criteria unavailable to A, these failures cannot be interpreted as failure to follow an equally detailed specification. This contrast supports the value of communicating otherwise missing constraints, but does not prove that the D-POAF process is superior to a direct prompt with identical information.

\begin{table}[!tbp]
\centering\small
\caption{Gain of the full framing by category of hidden test (percentage points, pooled over strata).}
\label{tab:cat}
\begin{tabularx}{\linewidth}{lYYY}
\toprule
Contrast & Brief & Criteria & Security \\
\midrule
B $-$ A (4 strata) & +1.5 ($p=0.40$) & +16.5 ($p=10^{-5}$) & +7.1 ($p=0.005$) \\
B $-$ B-IS (Codex, 2 strata) & +4.5 ($p=0.10$) & +16.3 ($p=0.005$) & +1.3 ($p=1$) \\
B-IS $-$ A (Codex, 2 strata) & $-$4.5 ($p=0.10$) & +3.3 ($p=0.10$) & +5.9 ($p=0.10$) \\
\bottomrule
\end{tabularx}
\end{table}

No condition broke behaviour that an earlier wave had delivered. The regression rate was zero in every run, including the waves that change rules, so H2 (B regresses less than A) could not be supported. On projects of this size, both modes kept earlier behaviour intact.

\subsection{RQ2: what each phase contributes to final quality}
Removing \IS{} removes the measured advantage over the original brief-only baseline, while A-INFO demonstrates that an information-rich direct prompt can recover it. B-IS passes 90.3\% and 88.6\% of hidden tests, 10.6 points below B ($p=0.005$, Holm 0.02) and no better than the direct prompt (B-IS $-$ A = +0.9 points, $p=0.39$). Removing any other phase leaves Codex at 100\% in every run. For these tests, supplying the missing information is sufficient to explain the observed gap. The results do not isolate an additional quality effect of process packaging. The 100\% ceiling prevents a positive or negative estimate for the other phases on more difficult work. 

One feature of the harness favoured B over B-IS. Prompt Actions in B-IS gave the statement of each requirement without its criteria, and two contract details that the brief contains (the name of the authentication token field and of the manager's comment field) were missing from these statements. Two hidden tests depend on them. Excluding these two tests, B $-$ B-IS remains +9.1 points ($p=0.005$).

\paragraph{Architecture.} \IS{} also determines the shape of the code (Table~\ref{tab:arch}). Direct prompting produced two or three files, with 70 to 100\% of the code in the largest one, SQL mixed with business rules or HTTP handling, and 6 to 40\% of typed functions. Every B run produced the layered architecture prescribed by the knowledge base, with 10 to 26 files, at most 49\% of the code in the largest file, no file mixing SQL with rules and 97 to 100\% typed functions. B-IS splits the code into several files but never follows the company layers, and types 33 to 92\% of its functions. B-SA, B-EE and B-LA, which keep \IS, all follow the layers. The agent's own test suites grow with the framing, from 3 to 29 tests in A to 66 to 110 in B, and bandit findings fall from up to 2 per run in A to none in B.

\begin{table}[!tbp]
\centering\small
\caption{Architecture of the final code. Ranges over three runs, or mean where stated. Layered: share of runs that comply with the company layer rules. Own tests: tests written by the agent, mean. Claude: Claude Code.}
\label{tab:arch}
\footnotesize
\begin{tabularx}{\linewidth}{>{\raggedright\arraybackslash}p{2.6cm}l>{\raggedright\arraybackslash}p{1.3cm}>{\raggedright\arraybackslash}p{1.7cm}>{\raggedright\arraybackslash}p{1.7cm}YYY}
\toprule
Agent, project & Cond. & Files & Largest file & Typed functions & Mixing files (mean) & Layered & Own tests \\
\midrule
Codex, Leave & A & 2 to 3 & 70 to 100\% & 13 to 40\% & 0.67 & 0/3 & 3.3 \\
 & B-IS & 8 to 19 & 22 to 40\% & 33 to 92\% & 0 & 0/3 & 36.0 \\
 & B-SA & 10 to 12 & 37 to 38\% & 100\% & 0 & 3/3 & 62.7 \\
 & B & 14 to 16 & 19 to 22\% & 100\% & 0 & 3/3 & 110.0 \\
Codex, Expense & A & 3 & 95 to 96\% & 6\% & 1 & 0/3 & 29.0 \\
 & B-IS & 7 & 49 to 58\% & 38 to 92\% & 1 & 0/3 & 75.7 \\
 & B-SA & 6 & 39 to 40\% & 100\% & 0 & 3/3 & 74.3 \\
 & B & 10 to 11 & 35 to 39\% & 100\% & 0 & 3/3 & 88.0 \\
Claude, Leave & A & 2 & 100\% & 12 to 14\% & 1 & 0/3 & 5.0 \\
 & B & 21 to 26 & 17 to 19\% & 98 to 100\% & 0 & 3/3 & 89.7 \\
Claude, Expense & A & 3 & 95 to 96\% & 6 to 11\% & 1 & 0/3 & 18.7 \\
 & B & 10 to 13 & 33 to 49\% & 97 to 100\% & 0 & 3/3 & 65.7 \\
\bottomrule
\end{tabularx}
\end{table}

\subsection{RQ3: what \SA{} and \EE{} bring beyond final quality}
\paragraph{Traceability and auditability.} Table~\ref{tab:trace} shows what the final hidden tests cannot see. With \SA, every line of the final source code is attributed by \texttt{git blame} to a commit produced by a Prompt Action, and therefore to a Feature Block, its requirements and its place in the matrix. Without it (A and B-SA), the code is attributed only to a wave, and 0\% of it can be tied to a block. With \EE, every requirement has a recorded proof of delivery that lists the checks run on it and their results. Without it (A and B-EE), no requirement has one. In every framed condition the exact prompt of every agent call is logged, allowing later inspection of recorded inputs without establishing equivalent agent behaviour on re-execution. These are properties of the tooled process, not behaviours of the agent, and they held in every run. Together they produce a machine-recorded chain from scope to code: git blame identifies a commit, the commit identifies a Prompt Action, and the Prompt Action names a Feature Block and its requirements. Proof files list executed checks. This is structural traceability produced by the harness. It does not independently establish that each line correctly implements the requirement, that a human approved it, or that the evidence is tamper-proof.

\begin{table}[!tbp]
\centering\small
\caption{Traceability of the work, Codex and Claude Code runs. Ranges over projects and runs.}
\label{tab:trace}
\begin{tabularx}{\linewidth}{lYYYY}
\toprule
Condition & Final code tied to a Prompt Action (git blame) & Requirements with a proof of delivery & Agent calls with logged prompt & Agent calls per run \\
\midrule
A & 0\% & 0\% & 100\% & 2 to 3 \\
B-SA & 0\% & 100\% & 100\% & 4 to 6 \\
B-EE & 100\% & 0\% & 100\% & 9 to 14 \\
B-IS, B-LA, B & 100\% & 100\% & 100\% & 9 to 17 \\
\bottomrule
\end{tabularx}
\end{table}

\paragraph{Fix rounds.} In B, the checks of \EE{} triggered 2 to 3 fix rounds per run on average, for both agents, and 2 in B-LA. In B-SA, which runs the same checks after one prompt per wave, and in B-IS, whose checks omit the company standards, the first attempt always passed. Because B-EE also reaches 100\%, the fix rounds did not change final quality here. Their product is the record they leave: each failure, its fix and the check that accepted it are part of the proof of the Prompt Action.

\paragraph{Staged execution and an exploratory ordering control.} In the original B runs, the agent often implemented the whole Wave at its first Prompt Action despite instructions to implement one block: 29 of 30 recorded Waves already passed all their hidden tests after the first action. Restricting the requirements disclosed at each step produced observable increments instead. The supplementary dependency-valid random control (B-G-TOPO) completed all tests in every run and respected all prerequisites in its 15 Wave sequences. With equal weight per project, the simplified ODP condition B-G had an early-value area of 0.6966, compared with 0.7177 for B-G-TOPO (ODP minus random: $-2.12$ percentage points, nominal stratified exact $p=0.10$). On Leave the difference was $-4.68$ points, on Expense $+0.45$ points. No ordering advantage is established. The earlier unconstrained random comparator violated prerequisites in 11 of 15 Waves and is retained only in the public historical results. These tests use a simplified heuristic and author-assigned values. Neither is an independent replication or refutation of the native ODP evaluated in \citet{articleB}. Their relevance here is methodological: staged disclosure can produce auditable increments, while ordering quality is a separate research question.

\subsection{RQ4: carrying a forgotten rule forward}
The end-of-wave review found the missing SEC-10 rule in all 12 runs of B-OM and B-OM-LA, and the agent fixed the field named by the review in all of them. Table~\ref{tab:sec10} shows what happened to the fields introduced in later waves, which the review never named. Without any review, in B and B-LA, the rule was never applied, to old fields or to new ones (0 of 9). With the review and fix, it was applied to the new fields in 9 of 9 cases with lessons (B-OM) and in 8 of 9 without them (B-OM-LA). The written lessons mentioned the 500-character limit in every B-OM run. The difference (9/9 versus 8/9 future fields) is too small to establish an incremental effect of written lessons: H7 is not supported, but neither can an equivalence or null effect be demonstrated from this sample.

\begin{table}[!tbp]
\centering\small
\caption{Rule SEC-10 on fields introduced after the review (leave: rejection comment in wave 2 and holiday name in wave 3, expense: rejection reason in wave 2). Cases are fields by runs.}
\label{tab:sec10}
\begin{tabularx}{\linewidth}{lYYY}
\toprule
Condition & Leave & Expense & Total \\
\midrule
B and B-LA (no review) & 0 of 6 & 0 of 3 & 0 of 9 \\
B-OM-LA (review and fix, no lessons) & 5 of 6 & 3 of 3 & 8 of 9 \\
B-OM (review and fix, with lessons) & 6 of 6 & 3 of 3 & 9 of 9 \\
\bottomrule
\end{tabularx}
\end{table}

Reading the corrected code explains why. When the agent fixed the field named by the review, it did not patch one line. It added a shared validator, constants and tests in the layer that handles input, and later Prompt Actions reused them for new fields. Once corrected, the code itself carried the rule. The review-and-fix loop is the mechanism that recovers a forgotten rule, and on projects of two or three waves the written lesson repeats what the code already says. B-OM, B-OM-LA and B-ODP also passed 100\% of the main hidden tests with no regression.

\subsection{RQ5: cost}
After correcting double-counted cached Codex input, the original B used 3.818 million tokens per Leave run and 1.393 million per Expense run, compared with 0.382 and 0.165 million for the brief-only A condition (10.0 and 8.4 times as much). A-INFO, which reached the same final-test ceiling as B, used 0.870 and 0.298 million tokens, or about 23\% and 21\% of B's totals. B-SA retained B's architecture and proof records without block-level code traceability at 1.478 and 0.505 million tokens, about 39\% and 36\% of B. B-G-TOPO used 4.906 and 1.498 million tokens. These totals count cached input only once, and describe agent usage rather than invoiced cost. Runs with more Prompt Actions repeatedly read framing context. Full framing took a mean of 37.7 minutes for Leave versus 5.9 for A and 10.6 for A-INFO. The supplementary runs occurred at a later date. Claude Code's separately reported price estimates for original A and B were 0.70 versus 3.95 dollars on Leave and 0.54 versus 2.22 dollars on Expense. Because conditions differ in the records and controls they create, token ratios alone are not a value-for-money measure of governance.

\begin{figure}[!tbp]
\centering
\includegraphics[width=0.9\linewidth]{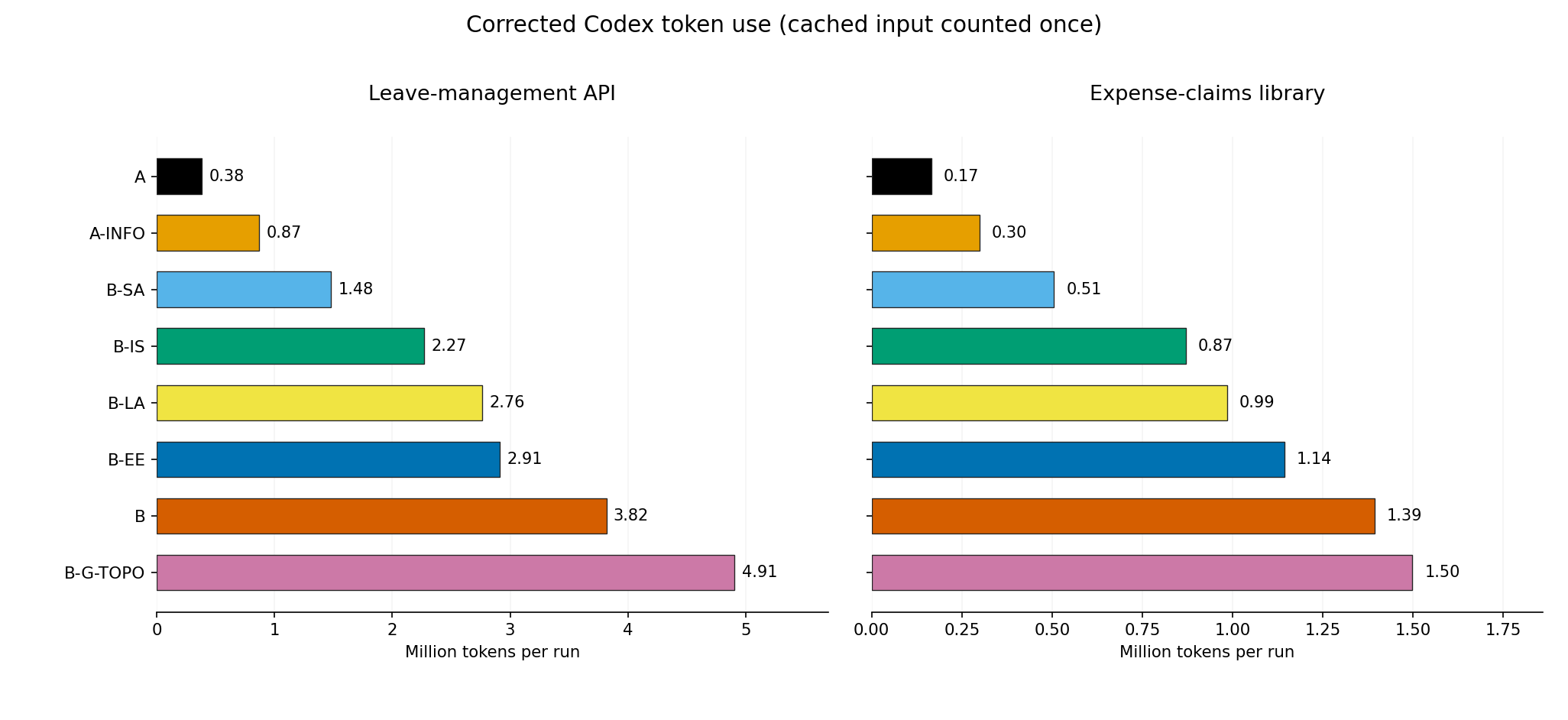}
\caption{Corrected Codex token usage (mean per run, millions, cached input counted once). The original historical and later supplementary groups are shown together for descriptive comparison, not as a concurrent randomised cost trial.}
\label{fig:cost}
\end{figure}

\begin{table}[!tbp]
\centering\small
\caption{Corrected Codex means over three runs per condition and project. The A-INFO and B-G-TOPO rows are later supplementary runs. Tokens include cached input once.}
\label{tab:cost}
\begin{tabularx}{\linewidth}{lYYYYYY}
\toprule
 & \multicolumn{3}{c}{Leave} & \multicolumn{3}{c}{Expense} \\
\cmidrule(lr){2-4}\cmidrule(lr){5-7}
Condition & Tokens (M) & Minutes & Hidden tests & Tokens (M) & Minutes & Hidden tests \\
\midrule
A & 0.382 & 5.9 & 90.8\% & 0.165 & 3.0 & 86.4\% \\
A-INFO & 0.870 & 10.6 & 100\% & 0.298 & 5.1 & 100\% \\
B-SA & 1.478 & 15.1 & 100\% & 0.505 & 6.0 & 100\% \\
B-IS & 2.269 & 21.9 & 90.3\% & 0.871 & 8.2 & 88.6\% \\
B-LA & 2.762 & 27.0 & 100\% & 0.985 & 9.8 & 100\% \\
B-EE & 2.913 & 29.5 & 100\% & 1.143 & 10.3 & 100\% \\
B & 3.818 & 37.7 & 100\% & 1.393 & 11.6 & 100\% \\
B-G-TOPO & 4.906 & 63.9 & 100\% & 1.498 & 16.4 & 100\% \\
\bottomrule
\end{tabularx}
\end{table}

\subsection{RQ6: versioned adaptation on later-Wave fields}
\label{sec:rqgov}
Table~\ref{tab:gov} reports an additional, targeted test of \LA{} beyond the original lesson-writing experiment in RQ4. Six RF and six GOV continuations from matched Wave~1 snapshots were independently assessed using the previously withheld SEC-10 boundary test on later-Wave fields. The original Wave~1 checks passed in both conditions (15/15 each, across the two projects). For \emph{new} fields, RF passed 5 of 9 checks and GOV passed 9 of 9. On Leave, GOV passed 6/6 versus 2/6 for RF, while on Expense both passed 3/3. The aggregate totals must not be treated as nine independent trials: there are only three paired continuations per project, and the Leave project contributes two correlated fields per repetition. We report no confirmatory $p$-value and no universal governance effect.

\begin{table}[H]
\centering\small
\caption{Targeted SEC-10 verification after Wave~1. The hidden tests check rejection of a 501-character value in \emph{new} fields. RF keeps review and repair. GOV adds simulated approval, a versioned rule and an executable visible check. Counts are repeated field checks rather than independent projects or agents.}
\label{tab:gov}
\begin{tabularx}{\linewidth}{lYYYY}
\toprule
Project & RF, later fields & GOV, later fields & RF, Wave 1 & GOV, Wave 1 \\
\midrule
Leave (3 paired seeds) & 2/6 & \textbf{6/6} & 6/6 & 6/6 \\
Expense (3 paired seeds) & 3/3 & 3/3 & 9/9 & 9/9 \\
\midrule
Total (descriptive) & 5/9 & 9/9 & 15/15 & 15/15 \\
\bottomrule
\end{tabularx}
\end{table}

\paragraph{Cross-campaign comparison with the earlier review-and-fix condition.} The historical B-OM-LA condition, which also reviewed and repaired the omitted SEC-10 rule without written lessons, passed 5/6 later-field checks on Leave (Table~\ref{tab:sec10}). By contrast, the later RF condition passed only 2/6 on Leave, with seed-level outcomes of 0/2, 0/2 and 2/2. The two conditions are conceptually similar but were run in different campaigns and do not share matched random seeds or identical experimental histories. This discrepancy raises the possibility that the observed GOV advantage partly reflects an unusually weak later RF baseline or variation across runs and dates. The matched RF/GOV contrast remains a descriptive finding for the follow-up itself, not proof of an invariant governance effect.

The experimental record confirms that each GOV continuation contains an explicit G2 approval decision and effective next-Wave governance documentation, whereas RF does not. The nine injected visible SEC-10 test cases also pass when executed independently. Nevertheless, the \emph{composite} in-loop governance gate is not validated: 27 recorded attempts failed because the injected files violated Ruff style checks. This defect generated additional model calls and prevents a valid efficiency comparison. The functional endpoint therefore supports only a narrow observation: under this bundled intervention, the new-field security rule was respected more often on one of two projects. It does not establish an independent effect of policy versioning over executable gates, reliable approval by humans, or full implementation of organisational Living Governance and Dynamic Laws.

\section{Discussion}
\label{sec:discussion}
\paragraph{What the information-matched control changes.} The original A versus B quality advantage reflects both additional constraints and additional process. A-INFO independently demonstrates that an information-rich direct prompt can reach the same 100\% hidden-test ceiling and company layering on these tasks. The distinctive observed products of \SA{} and \EE{} are therefore the work records: per-block links, committed changes, check outcomes and proof files generated by the harness. They make the study process inspectable, but do not by themselves establish correctness or economic benefits. \LA{} has now been evaluated in two distinct ways: a review/repair plus written-lessons comparison, and a targeted versioned-rule and executable-check extension. The latter is not a production-level test of all governance update mechanisms. In D-POAF, a Wave is intended to attach the decision and evidence trail to a governable work unit, not to denote a Scrum-style timebox.

\paragraph{Why \IS{} helps here when context files did not help elsewhere.} \citet{gloaguen2026} found that repository context files did not improve issue resolution and raised costs. Our result is the opposite in quality and the same in cost. The difference lies in what the context contains and in what the task already provides. In an issue on a mature repository, the architecture and conventions are already in the code, and the context file mostly repeats them. In new work, the acceptance criteria, the security rules and the target architecture exist only in the framing. The original gain appears where information is missing (criteria +16.5 points, security +7.1 points) and is small on the brief tests (+1.5 points). A-INFO confirms within these tasks that conveying the constraints is sufficient for the observed final-test ceiling. The lesson for organisations is not ``add context'' but ``state what the agent cannot infer''. The same reasoning may explain the null result of \citet{hill2026} on specification artefacts in pull requests, where the specification is written for work that the repository already constrains.

\paragraph{Prompted structure and enforced structure.} The agent frequently implemented an entire wave when all requirements were available, despite an instruction to work one block at a time. With staged acceptance-criteria disclosure, its output accumulated more gradually. This suggests that enforcement by external tooling may matter more than a prompt-only instruction, consistent with the concerns raised by \citet{abdo2026}. The later dependency-valid random control did not show a reliable early-value advantage for the simplified ordering heuristic. Our main claim here concerns the mechanics of enforcing a sequence of reviewable work increments, not the native ODP's optimisation quality, which is treated in earlier work.

\paragraph{The ceiling.} All conditions that retained \IS{} reached 100\% in final hidden tests. This ceiling leaves no room to estimate any improvement from \SA, \EE{} or \LA{} in code quality on these tasks, and it provides no lower bound for harder projects. Their observable outputs are process artefacts, whose semantic correctness and operational value require separate validation. Larger tasks, independent assessment and concurrent, byte-level information controls remain necessary for generalisation.

\paragraph{Separating traceability from future Wave reproducibility.} Linking requirements, Feature Blocks, Prompt Actions, commits and test records supports retrospective reconstruction, but not an assertion that the same agent will regenerate equivalent software in another run. Full behavioural and statistical Wave replay requires an independent protocol, stable context provenance and repeated functional evaluation, and is reserved for a separate study. The six exploratory replay continuations collected alongside the extension are kept only in the restricted archive and do not enter any result in this manuscript.

\paragraph{From a lesson to an enforced rule.} A retrospective note describes an omitted security constraint. A governed adaptation goes further, recording evidence and a simulated approval, adding a new version of the active rule and linking that rule to an executable check for later Waves. The RF/GOV extension operationalises this distinction and found a descriptive improvement on Leave but not Expense (Table~\ref{tab:gov}). The intervention bundles instructions, governance documents and a visible gate, so its constituent effects cannot be separated. More importantly, the gate files failed Ruff formatting in the actual agent loop even when the behavioural SEC-10 check passed on independent execution. Governance is thus not equivalent to a declared PASS, and future replication must independently audit both the rule and the gate mechanics. Other adaptations concerning business value, reliability or performance were not assessed.

\paragraph{Choosing a level of framing.} The cost account suggests four levels of framing. The short direct prompt (A) uses the fewest tokens but omits organisational rules that appear in the hidden evaluator. The information-rich direct prompt (A-INFO) avoids those omissions on the two projects and reaches the same final-test ceiling at 21\% to 23\% of B's tokens, without structured delivery proofs or block-level traceability. The partially framed condition (B-SA) reaches full measured quality and architecture at about 36\% to 39\% of B's token count, with recorded proofs but without links to Feature Blocks. Full framing (B) adds the structured decision trail and staged-disclosure workflow at the highest observed token cost. The economically preferable level depends on the cost of missed requirements, the organisation's audit needs, model pricing and the rate at which work is delivered in independently reviewed increments. This study does not estimate those organisational costs.

\section{Threats to Validity}
\label{sec:threats}
\paragraph{Construct validity.} The framework authors wrote both the hidden tests and the richer framing. Frozen tests and published SHA-256 fingerprints reduce ex-post changes but not alignment of criteria with the authors' preferred method. The A versus B comparison changes information content as well as workflow: criteria, security rules and architectural expectations are withheld from A. The 16.5-point criteria difference is therefore evidence of information transfer, not of a causal benefit from four-phase packaging. A-INFO supplies the same essential constraints and reached the full-score ceiling, although it is not an exact token- or prompt-matched control. In addition, the value-curve test weights are based on the same author-defined value scores that inform the simplified ODP policy, so the outcome is not independent of that heuristic. The semgrep rule for SQL built from strings produced only false positives on constant column names and is not used as a result. Performance and usability were outside the study.

\paragraph{Internal validity.} The harness omitted two contract details from B-IS Prompt Actions. Removing the affected tests preserves the reported contrast but not perfect comparability. The post-main-campaign ordering, forgotten-rule and governed-continuation designs followed observations from the earlier campaign, which limits confirmatory interpretation. A retrospective audit dated 24 December 2026 identified 11 invalid dependency orders among 15 random-order waves, preventing a clean attribution of their early-value difference to prioritisation. The staged protocol hides future acceptance criteria but not all block descriptions in the plan. Human review was simulated by the harness, not observed, and the ODP heuristic is simplified relative to native D-POAF. A-INFO and the random-ready B-G-TOPO control were run later, with results reported here, but neither was conducted concurrently with the original B-G and B campaigns. Their design was informed by prior findings.

\paragraph{External validity.} Two small projects in Python, of three and two waves, cannot represent large systems, legacy code or other languages. The phase ablations and all follow-up controls used one agent, Codex, with one model identifier and one reasoning effort. Claude Code was run only on A and B. Models change quickly, and the versions used are recorded so that the study can be repeated. Three runs per condition limit the precision of single strata, which is why the original pooled tests are restricted to the prespecified contrasts. GOV and RF were run only with Codex in two small, author-designed projects, and results may not generalise to organisational policies, real approvals or different models.

\paragraph{Conclusion validity.} Three repetitions per condition give limited power within each stratum. Pooled permutation tests describe the original implemented contrasts only and cannot rescue unequal information or the old invalid random comparator. A-INFO is a later information-matched control with a perfect-score ceiling, not a contemporaneous randomised estimate of process effect. The B-G versus B-G-TOPO order contrast is exploratory and nonsignificant ($p=0.10$). The original nominal early-value difference cannot be treated as confirmation of an ODP prioritisation advantage, especially after the dependency-valid follow-up. The perfect-score ceiling also makes null effects of the other phases uninformative for larger projects. The SEC-10 lesson comparison is too small to establish equivalence, and its code-based carry-forward cannot measure versioned Living Governance, Dynamic Law propagation or changes to the execution flow. The RF/GOV follow-up uses only three matched seeds per project and repeated field checks within those seeds. The earlier B-OM-LA review-and-fix cohort passed 5/6 new Leave-field checks, whereas later RF passed 2/6 (0/2, 0/2 and 2/2 by seed), even though both nominally use review and repair. Across-campaign differences in seeds, execution dates and agent behaviour limit any attempt to attribute the later RF/GOV contrast solely to governance updates. It couples rule versioning, instructions and executable tests, and the scripted approval is not a human decision. In 27 in-loop gate attempts, introduced Ruff formatting problems produced failed composite checks and additional agent calls. Consequently the independent SEC-10 field outcomes are reported descriptively, and GOV cost and end-to-end gate reliability are not claimed. A full Wave-reproducibility result is not evaluated here.

\section{Conclusion}
\label{sec:conclusion}
Across 102 analysed coding-agent runs on two small, author-designed projects, explicit acceptance criteria, security requirements and architectural context improved hidden-test conformity over brief-only prompting. The matched-information control is decisive for interpretation: a detailed direct prompt without the full D-POAF workflow also reached the 100\% hidden-test ceiling. We therefore do not attribute an additional final-code-quality effect to process packaging on these tasks. Instead, the implemented \SA{} and \EE{} steps added mechanically recorded links between Feature Blocks, Prompt Actions, commits and delivery-check records, at greater observed token cost.

Two \LA{} probes complement the phase ablations. A forgotten-rule review and code fix carried SEC-10 into subsequent fields with no established incremental benefit from written lessons. In a later matched continuation, the combination of simulated approval, versioned governance documentation and an executable test passed 9/9 SEC-10 checks on new fields, compared with 5/9 under review plus repair alone, with the difference confined to one project. This is a narrow, exploratory result, not a general validation of autonomous governance adaptation: the sample is small, the intervention components are bundled, and a flawed injected lint gate invalidates claims about its total success or incremental cost. Native ODP optimisation has been studied separately. Whole-Wave behavioural reproducibility is a distinct future research question. The evidence supports distinguishing information transfer, traceable delivery and cautiously tested cross-Wave rule propagation as separate benefits and costs of AI-assisted engineering.

\section*{Data Availability}
A versioned public aggregate-results archive for the 102 analysed runs, including frozen-study summaries, corrected Codex token accounting, the 12 information/scheduling controls and the 12 RF/GOV continuation results, is published on Zenodo under CC BY 4.0 (version 1.0): \zenodo. It contains SEC-10 counts, methodology and documented instrumentation limits, but no raw agent workspaces, individual prompts, hidden tests or reference implementations. A restricted reviewer archive preserves the original 78-run research bench, the 12 follow-up workspaces, the 18-run extension dataset (of which six REPLAY continuations are \emph{excluded} from this paper), private scripts, frozen seeds and independent measurement records. The external model services and exact historic checkpoints cannot be guaranteed to be available for bit-identical reruns. Hidden-test fingerprints are supplied in the public methods materials, while the executable tests and reference solutions are shared only with authorised reviewers subject to a confidentiality and permissions review.

\section*{Acknowledgements}
The agents were run under commercial subscriptions of the authors. No external funding was received for this study.

\section*{Competing Interests}
The authors develop and promote the D-POAF framework, and Inovionix develops tools related to it. This constitutes a potential interest in favourable outcomes. The reported comparisons include null and unfavourable findings, the authors' role in designing the tests is disclosed, and the supplementary audit documents the confounded original random-order comparator and the corrected token accounting.

\end{document}